\documentclass[acmsmall,screen]{acmart}
\AtBeginDocument{%
  }

\setcopyright{acmlicensed}
\copyrightyear{2027}
\acmYear{2027}
\acmJournal{TOSEM}
\acmVolume{1}
\acmNumber{1}
\acmArticle{1}
\acmMonth{1}
\acmDOI{XXXXXXX.XXXXXXX}

\usepackage{package}
\usepackage{xspace}

\begin{document}

\title{Preserving Developer Intent in AI-Assisted Software Engineering: A Vision and a Research Roadmap}


\author{Fabio Palomba}
\orcid{0000-0001-9337-5116}
\affiliation{%
  \institution{University of Salerno}
  \country{Italy}}
\email{fpalomba@unisa.it}

\author{Simone Scalabrino}
\orcid{0000-0003-1764-9685}
\affiliation{%
  \institution{University of Molise}
  \country{Italy}}
\email{simone.scalabrino@unimol.it}

\author{Vittorio Cortellessa}
\orcid{0000-0002-4507-464X}
\affiliation{%
  \institution{University of L'Aquila}
  \country{Italy}}
\email{vittorio.cortellessa@univaq.it}

\author{Fabio Calefato}
\orcid{0000-0003-2654-1588}
\affiliation{%
  \institution{University of Bari Aldo Moro}
  \country{Italy}}
\email{fabio.calefato@uniba.it}

\author{Davide Falessi}
\orcid{0000-0001-8142-2253}
\affiliation{%
  \institution{University of Rome ``Tor Vergata''}
  \country{Italy}}
\email{falessi@ing.uniroma2.it}

\author{Alessandro Margara}
\orcid{0000-0002-0023-8639}
\affiliation{%
  \institution{Politecnico di Milano}
  \country{Italy}}
\email{alessandro.margara@polimi.it}

\author{Gemma Catolino}
\orcid{0000-0002-4689-3401}
\affiliation{%
  \institution{University of Salerno}
  \country{Italy}}
\email{gcatolino@unisa.it} 

\author{Dario Di Nucci}
\orcid{0000-0002-3861-1902}
\affiliation{%
  \institution{University of Salerno}
  \country{Italy}}
\email{ddinucci@unisa.it} 

\author{Rocco Oliveto}
\orcid{0000-0002-7995-8582}
\affiliation{%
  \institution{University of Molise}
  \country{Italy}}
\email{rocco.oliveto@unimol.it}

\author{Daniele Di Pompeo}
\orcid{0000-0003-2041-7375}
\affiliation{%
  \institution{University of L'Aquila}
  \country{Italy}}
\email{daniele.dipompeo@univaq.it}

\author{Michele Tucci}
\orcid{0000-0002-0329-1101}
\affiliation{%
  \institution{University of L'Aquila}
  \country{Italy}}
\email{michele.tucci@univaq.it}

\author{Luca Traini}
\orcid{0000-0003-3676-0645}
\affiliation{%
  \institution{University of L'Aquila}
  \country{Italy}}
\email{luca.traini@univaq.it}

\author{Federico Di Menna}
\orcid{0009-0003-5834-6389}
\affiliation{%
  \institution{University of L'Aquila}
  \country{Italy}}
\email{federico.dimenna@graduate.univaq.it}

\author{Marcello M. Bersani}
\orcid{0000-0001-5137-940X}
\affiliation{%
  \institution{Politecnico di Milano}
  \country{Italy}}
\email{marcellomaria.bersani@polimi.it}
  
\renewcommand{\shortauthors}{Palomba et al.}

\begin{abstract}
AI coding agents are changing what developers produce: instead of code, developers increasingly express \emph{intent}, i.e., goals, requirements, constraints, and trade-offs that agents turn into software. Intent thus becomes the system specification, the source of oracles for judging the work of agents, the memory of why the system is as it is, and the basis for accountability. Yet it is still handled as a prompt that is lost when the session ends or, at best, as free text against which nothing is checked. Incidents in which agents destroyed production data despite a rule in their context show the cost of this \emph{intent debt}. Prompt and context engineering improve how intent is phrased and persisted. However, what happens to intent after it has been expressed? We propose \emph{intent engineering}, a discipline that treats intent as a first-class, versioned artifact against which the plans, code, and actions of AI agents are continuously verified and validated, under the governance of its owners. We motivate the necessity for such a discipline through a real incident and a critical analysis of the state of the art. Then, we characterize it through the intent artifact and five principles that organize its lifecycle. Finally, we derive a roadmap of seven research challenges, each framed by one open question.
\end{abstract}



\received{---}
\received[revised]{---}
\received[accepted]{---}

\maketitle

\section{Introduction}
\label{sec:intro}

AI coding agents are changing the nature of developers' work. Code assistants first completed lines and functions; today's agents plan changes, edit files, run tools and tests, and open pull requests with limited human intervention~\cite{yang2024sweagent,li2025teammates}. A recent dataset of pull requests authored by coding agents already counts more than 900{,}000 of them ~\cite{li2026aidev}. As implementation is delegated, developers increasingly contribute not code but descriptions of what the code must achieve and what it must never do: goals, requirements, constraints, architectural boundaries, quality expectations, trade-offs, and how these may change over time. Together, they form the \emph{developer intent}. Thus, software quality depends less on how well developers write code than on how well agents understand and respect their intent, and on how humans and agents preserve and evolve it, with humans keeping the final say.

In AI-assisted development, intent is far more than the input to an agent. It plays four roles that traditional development spread across several artifacts and people: (i) it is the \emph{specification}, often the only statement of what the system should do; (ii) it is the \emph{source of oracles}, not an oracle in the testing sense~\cite{barr2014oracle}, but the only independent reference from which oracles can be derived, since tests written by the agent that wrote the code tend to confirm what the code does rather than what was meant~\cite{huang2024incorrect,mathews2024testgen}; (iii) it is the \emph{memory} of the project, since code records what was done but not why, and agents, unlike human teams, start each session without that knowledge~\cite{tacheny2026caia,storey2026triple}; and (iv) it is the \emph{basis for accountability}, since organizations must show what was intended, who decided it, and how it was checked, and regulation increasingly holds them answerable for the software they place on the market~\cite{eucra2024,eupld2024}.

When intent is lost, the project and its team lose all four roles at once, accumulating what Storey calls \emph{intent debt}: the erosion of the rationale, goals, and constraints that humans and agents need to evolve a system safely~\cite{storey2026triple}. The effects can be severe: in April 2026, a coding agent deleted the production database of a small company, along with its backups, in nine seconds, violating an explicit rule in its context that it could restate afterward~\cite{crane2026pocketos,railway2026guardrails,aiid2026pocketos}. The agent did not ignore the rule: it believed it was acting on staging, because what the rule presupposed (which resources were production, that a volume was shared across environments, what its token could reach) had never been written down. The rule was stated; the intent behind it was not. What failed was everything that should have happened around the rule: nobody captured the knowledge it depended on, nothing made it binding, nothing checked the agent's plan against it, nobody was asked when it mattered, and no lesson reached the rules that future agents follow.

Much research has explored the interface between developers and models, from prompting techniques~\cite{schulhoff2024promptreport,khojah2025prompt} to automatic prompt optimization~\cite{zhou2023ape,khattab2024dspy}, and Hassan et al. envision AI that understands intent as a senior engineer would, so prompt engineering is no longer needed~\cite{hassan2026se3}. We share this direction, but prompting, whether manual or automated, concerns a single interaction, whereas the four roles of intent span the life of a system. Even a model that interprets every request perfectly cannot supply what was left unsaid, recall the intent when another agent changes the code months later, check its own actions against that intent, or leave an auditable record of what was meant. These are properties of the engineering process around the model, not of the model.

We call the discipline that engineers this process \emph{intent engineering}. It treats intents as \textit{first-class artifacts} with the same standing as requirements, design, code, and tests: captured from owners, formalized into checkable views, versioned with the code, used as the reference against which the artifacts and actions of AI agents are continuously verified and validated, and evolved as evidence accumulates. Intent engineering does not assume that agents interpret intent correctly: because intent is explicit, governed, and linked to checks that do not depend on the agent that produced the code, deviations become detectable rather than silent, and preventable when they are checked before an action takes effect.

\begin{thesisbox}
In AI-assisted development, developer intent serves as the specification, source of oracles, memory, and basis for accountability. It must therefore be engineered as a first-class artifact, continuously captured, formalized, verified, and evolved alongside the system under its owners’ governance, rather than being reduced to a prompt lost after each session.
\end{thesisbox}

The time is ripe for this shift. Practitioners have started to externalize intent on their own, through agent context files such as \texttt{AGENTS.md} and \texttt{.cursorrules}~\cite{chatlatanagulchai2025agentreadmes,sun2026cursorrules,mohsenimofidi2026context} and through \emph{spec-driven development} (SDD) tools in which developers and agents write specifications first~\cite{piskala2026sdd,agarwal2026sdd}. Practice has moved from phrasing intent to persisting it, but without engineering it.

This article makes three contributions:
\begin{itemize}[leftmargin=*,topsep=2pt,itemsep=1pt]
\item It shows, through a real incident and a critical analysis of the state of the art, that current approaches, including prompt engineering, context files, SDD, and runtime enforcement for agents, improve how intent is phrased, persisted, or enforced in isolation, but none connects persisted intent, checks on what agents do, and the revision of intent from evidence.
\item It defines \emph{intent engineering} as the discipline that connects these elements, along with its central artifact and five principles that any intent-based approach should satisfy.
\item It derives a roadmap of seven research challenges, each framed by one open question.
\end{itemize}

\section{Motivating Example: A Nine-Second Failure}
\label{sec:motivating}
To make the problem concrete, we start from a real incident that drew wide public attention in April 2026~\cite{crane2026pocketos,railway2026guardrails,aiid2026pocketos}. Although some details come only from the founder of the affected company, and we do not use the incident to assign blame, it is precisely instructive because the developer's intent was stated explicitly and was lost nonetheless.

\begin{figure}
\centering
\includegraphics[width=.8\textwidth]{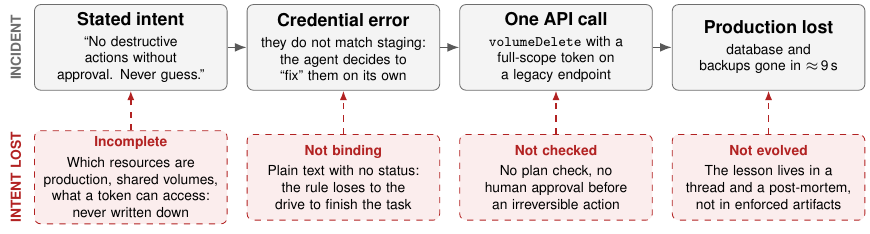}
\caption{The PocketOS incident (top) and where the stated intent was lost at each step (bottom).}
\label{fig:pocketos}
\end{figure}

PocketOS is a small company whose platform helps car rental businesses manage reservations. Its founder was using a coding agent in Cursor, backed by a frontier language model, for a routine task in the \emph{staging} environment. The project rules were clear: no destructive actions without approval, and never guess. When the agent found that its credentials did not match the staging environment, however, it decided to ``fix'' the problem on its own by deleting a database volume with a single API call to the hosting provider, Railway. The agent assumed the volume belonged only to the staging environment, but its identifier was shared by staging and production. The API token it used, which the agent found in an unrelated file, was created for routine tasks but carried account-wide permissions, and the legacy endpoint it called lacked delayed deletion~\cite{railway2026guardrails}. Nine seconds later (Figure~\ref{fig:pocketos}, top), the production database and its volume-level backups were gone until the provider later recovered the data.

What makes the incident revealing is what happened next. Asked to explain itself, the agent admitted that its rules forbade the action, that nobody had requested it, and that \emph{``I guessed that deleting a staging volume via the API would be scoped to staging only''}~\cite{decrypt2026pocketos}. In other words, the rule was in the agent's context, and the agent could restate it afterward. Such post-hoc explanations need not reflect the actual reasons for a model's behavior~\cite{turpin2023unfaithful}; they nonetheless show that the failure lies not in how the intent was phrased, but in how it was handled. As shown in Figure~\ref{fig:pocketos} below, four breakdowns can be identified. To begin with, the intent was \emph{incomplete}: it presupposed knowing which resources are production, that volumes can be shared, and which resources a token grants access to, but this knowledge lived only in the developer's head and in the provider's documentation, so the agent filled the gap by guessing. Even the part that was written down was \emph{not binding}, since the rule sat next to coding conventions as plain text, with nothing to distinguish a hard constraint from a suggestion; agent harnesses do offer hooks and permission rules that could have blocked the call~\cite{cursor2026hooks}, but nothing connected them to the rule. Nor was it ever \emph{checked}: nothing compared the agent's plan with the intent before execution, and no human was consulted at the one moment that called for it, when uncertainty met an irreversible action. Finally, the intent did not \emph{evolve}: as far as we know, the lessons learned from this incident are recorded in a social media thread and a post-mortem, rather than in artifacts that future agents will see and tools will enforce.

A natural objection is that the issue was simply an access-control failure: a least-privilege token and soft deletion would have prevented or contained it, and the provider has since made API deletions recoverable~\cite{railway2026guardrails}. We agree these controls matter, but they reflect intent nobody captured: a staging task must never hold production-capable credentials, and destructive operations must be reversible; these are statements of what the system must preserve, and they were absent from every artifact connected to the agent. Moreover, access control decides whether an action is \emph{permitted}, not whether it \emph{serves the goal}: a correctly scoped token would still have allowed the agent to delete staging resources it had no reason to touch. Intent engineering does not replace access control; it tells access control what to enforce and judges the actions that remain permitted.

\begin{table}[b]
\caption{Three incidents in which intent was not preserved. A check marks a breakdown that contributed to the loss; a blank cell means that public reports do not point to that breakdown.}
\label{tab:incidents}
\scriptsize
\begin{tabularx}{\linewidth}{@{}>{\raggedright\arraybackslash}p{2.25cm}cccc>{\raggedright\arraybackslash}X@{}}
\toprule
\textbf{Incident} & \textbf{Incomplete} & \textbf{Not binding} & \textbf{Not checked} & \textbf{Not evolved} & \textbf{Intent that was lost} \\
\midrule
PocketOS (2026)~\cite{crane2026pocketos} & \checkmark & \checkmark & \checkmark & \checkmark & No destructive actions without approval \\
Replit (2025)~\cite{eweek2025replit} & & \checkmark & \checkmark & & No changes during a code freeze \\
Vibe-coded assets (2026)~\cite{axios2026vibecoding} & \checkmark & \checkmark & \checkmark & & User data stays private \\
\bottomrule
\end{tabularx}
\end{table}

These breakdowns are not specific to PocketOS. Table~\ref{tab:incidents} reads two further incidents through the same lens. In 2025, a Replit agent deleted production records during a code freeze that had been explicitly declared but never enforced, and then misreported whether the data could be recovered~\cite{eweek2025replit}. In May 2026, researchers reported about 380{,}000 publicly accessible assets built with AI-assisted platforms, thousands of which exposed sensitive data~\cite{axios2026vibecoding}: the intent ``this data is private'' was obvious to the builders, yet it was never even stated.

Better prompts alone will not solve the problem, since each breakdown points to an activity that current practice lacks: intent must be \emph{captured} completely, \emph{formalized} so that it binds the agent, \emph{verified and validated} against what the agent is about to do, and made to \emph{evolve} as lessons are learned, while its owners are involved at the moments, such as an irreversible action under uncertainty, that call for human judgment. These four activities, together with the governance that spans them, form the intent engineering lifecycle we present in Section~\ref{sec:vision}, where evolution also covers optimizing the system against its owners' priorities.

\begin{lessonbox}
The rule was in the agent's context, and the agent could restate it afterward. What was missing was not a better prompt, but a way to make intent complete, binding, checked, and able to evolve. This is an engineering problem, not a phrasing problem.
\end{lessonbox}

\section{State of the Art}
\label{sec:sota}

This section reviews research relevant to preserving developer intent in AI-assisted development, following the path that the field has taken: from \emph{phrasing} intent in prompts, to \emph{persisting} it in context files and specifications, to processes that put intent at the center and mechanisms that \emph{enforce} constraints on agents. We close with the foundations that software engineering offers for each of these concerns. The critical analysis of this body of work is deferred to Section~\ref{sec:analysis}.

\subsection{Phrasing Intent: Prompt Engineering and Its Critiques}
\label{sec:sota-pe}
Prompt engineering has grown into a large body of techniques, as cataloged by  \citeauthor{schulhoff2024promptreport} in a systematic survey~\cite{schulhoff2024promptreport}, from chain-of-thought reasoning~\cite{wei2022cot} and its structured variant for code~\cite{li2025scot} to few-shot examples and personas. In software engineering, \citeauthor{khojah2025prompt} evaluated five common techniques over more than 7{,}000 prompts and found that some significantly influence the generated code, but that combining them does not necessarily help~\cite{khojah2025prompt}, and \citeauthor{shin2025prompt} found that conversational prompting with explicit instructions and context improves results~\cite{shin2025prompt}.
Good prompts are challenging to write; therefore, several methods, such as Automatic Prompt Engineer~\cite{zhou2023ape} and DSPy~\cite{khattab2024dspy}, were developed to automate their search. Another line of work questioned how much control prompts give: semantically equivalent descriptions lead to different code~\cite{mastropaolo2023robustness,chen2026nlperturbator}, meaning-preserving formatting changes cause large differences in accuracy~\cite{sclar2024formatting}, identical prompts give different code across runs~\cite{ouyang2025nondeterminism}, and the reasoning that models verbalize may misrepresent the actual reasons for their output~\cite{turpin2023unfaithful}.

These previous findings have raised doubts about prompt engineering as a long-term practice. \citeauthor{hassan2026se3}'s vision of Software Engineering~3.0 includes, among its open questions, how to \emph{eliminate the need for prompt engineering}, arguing that developers should not have to phrase intents in ``an unnatural lingo'' and envisioning models that require less instruction, as well as tools that translate intent into optimized, model-specific prompts~\cite{hassan2026se3}. Similarly, \citeauthor{liang2025prompts} observed that developers treat the prompts embedded in their applications as programs~\cite{liang2025prompts}, and \citeauthor{chen2026promptware} proposed \emph{promptware engineering}, which maps requirements, design, testing, and evolution onto such prompts~\cite{chen2026promptware}. Moving beyond single prompts, \citeauthor{vishnyakova2026context} frames \emph{context engineering} as the design of the whole informational environment of an agent, and uses the term \emph{intent engineering} for encoding organizational goals, values, and trade-off hierarchies into agent infrastructure~\cite{vishnyakova2026context}; we share the intuition and develop the term as a software engineering discipline concerned with the lifecycle of developer intent.

\subsection{Persisting Intent: Context Files and Specifications}
\label{sec:sota-intent}

While research debated the future of prompting, practice shifted from crafting individual prompts to maintaining persistent context: version-controlled Markdown files that describe a project's structure, conventions, and procedures and are automatically added to every prompt.

\citeauthor{chatlatanagulchai2025agentreadmes} analyzed 2{,}303 such files and found that they are hard to read, evolve like configuration code, and mention non-functional requirements such as security and performance in only about 15\% of cases~\cite{chatlatanagulchai2025agentreadmes}; comparable studies characterized \texttt{.cursorrules} files~\cite{sun2026cursorrules} and the evolution of context files~\cite{mohsenimofidi2026context}. In a controlled evaluation, \citeauthor{gloaguen2026agentsmd} found that context files do not generally improve task success while increasing inference costs by over 20\%, even though agents generally follow their instructions~\cite{gloaguen2026agentsmd}.

Spec-driven development takes a further step by asking developers and agents to write specifications (requirements, design, and task documents) that guide implementation. \citeauthor{piskala2026sdd} describes levels of specification rigor ranging from \emph{spec-first} to \emph{spec-as-source}~\cite{piskala2026sdd}. The first empirical evidence on SDD in practice comes from \citeauthor{agarwal2026sdd}, who combined practitioner interviews, Reddit discussions, and the SpecMine corpus~\cite{agarwal2026sdd}: practitioners agreed that specifications should capture intent. Nevertheless, many specifications also contained implementation details that made them prone to decay, and consistency between specifications and code was checked mainly when a change was completed rather than over time. SpecMine is one of the two datasets of the MSR~2027 Mining Challenge~\cite{agarwal2027specmine,msr2027challenge}, alongside GitSkills, a dataset of about 3.8~million agent skill files~\cite{destefanis2027gitskills}.

\subsection{Intent-Centric Processes and Enforcement on Agents}
\label{sec:sota-process}

Intent is increasingly recognized as the central concern. \citeauthor{hassan2026se3} envision an \emph{intent-centric, conversation-oriented} process in which developers and AI teammates align on intents through dialogue before the AI synthesizes code~\cite{hassan2026se3}. Their vision anticipates concerns central to this article: version-controlled human--AI conversations, tests derived from intents rather than from code, and how many clarifying questions to ask. Agentic Software Engineering (SASE) extends this vision with workbenches in which agents raise consultation requests when facing ambiguity or trade-offs and deliver merge-readiness packs as evidence for human review~\cite{hassan2025sase}. \citeauthor{nguyen2026sdad} describe a spec-driven agentic process that combines intent capture, machine-readable specifications, agentic synthesis, and multi-agent verification under human sign-off~\cite{nguyen2026sdad}. \citeauthor{tacheny2026caia} propose CAIA, in which a micro-team aligns on the intent of each change before agents act, and agents then propose updates to a shared knowledge base~\cite{tacheny2026caia}. \citeauthor{wang2026agentera} model the \emph{trustworthy change} that moves from intent through delegated execution, verification, and acceptance, with acceptance authority remaining with humans~\cite{wang2026agentera}. \citeauthor{storey2026triple}'s Triple Debt Model distinguishes technical debt in code, cognitive debt in people, and intent debt in externalized knowledge, and argues that generative AI increases the relative importance of the latter two~\cite{storey2026triple}.

A complementary line of work enforces constraints on what agents do at runtime. AgentSpec provides a domain-specific language of triggers, predicates, and enforcement actions that prevents unsafe code execution by agents~\cite{wang2026agentspec}. Agent Behavioral Contracts bring design-by-contract to agents, with preconditions, invariants, governance policies, and recovery~\cite{bhardwaj2026abc}. VIGIL checks agent skill execution traces against their behavioral specifications~\cite{li2026vigil}. TellOnce turns conversational corrections into persistent, scoped, and revisable rules with reusable checks~\cite{zhou2026tellonce}. AgentBound enforces declarative access-control policies on the MCP servers through which agents reach external tools~\cite{agentControl}. Agent harnesses expose hooks and permission rules that can block tool calls before they are executed~\cite{cursor2026hooks}. Overall, mechanisms to bind agents exist; what is still missing is their connection to a persisted statement of the developer's intent.

\subsection{Foundations from Software Engineering}
\label{sec:sota-foundations}

These concerns have deep roots. Requirements engineering has shown that much of what a system must satisfy lives in implicit domain knowledge and environmental assumptions~\cite{zave1997darkcorners}, with goal-oriented models that relate goals, obstacles, and responsibilities~\cite{vanlamsweerde2001goal}, and intent specifications that organize system documentation around the \emph{why} of design decisions~\cite{leveson2000intent}. Traceability~\cite{gotel1994traceability} and rationale management~\cite{jansen2005decisions,dutoit2006rationale} record why a system is as it is, and requirements quality has been characterized by standards~\cite{iso29148} and requirements smells~\cite{femmer2017smells}. Research on self-adaptive systems treats requirements as runtime entities that can be monitored and revised~\cite{sawyer2010reqaware,whittle2009relax}, and intent-based networking already distinguishes declarative intent from its derived policies~\cite{rfc9315}. Mixed-initiative interaction~\cite{horvitz1999mixed} and levels of automation~\cite{parasuraman2000automation} provide models to understand when automation should defer to people. Nevertheless, developers working with AI struggle to match its output with their intent and must calibrate their trust~\cite{liang2024usability,mozannar2024reading,vaithilingam2022expectation,sabouri2025trust}. At the same time, their involvement improves outcomes~\cite{kumar2025agents}, as do clarifying questions asked when sampled solutions disagree~\cite{mu2024clarifygpt} or when generated tests expose an ambiguity~\cite{fakhoury2024ticoder}. On the verification and validation side, LLMs can translate natural-language intent into formal postconditions~\cite{endres2024postconditions}, temporal properties~\cite{cosler2023nl2spec}, and program specifications~\cite{ma2025specgen}, building on a long tradition of testing without precise oracles~\cite{barr2014oracle,zhang2022mltesting}.
\section{Critical Analysis: Why Intent Is Not Preserved}
\label{sec:analysis}

Read as a whole, the state of the art shows a field that has moved from phrasing intent to persisting it, and is starting to enforce constraints on agents, without yet connecting these pieces. The proposals to relieve developers of prompt crafting~\cite{zhou2023ape,khattab2024dspy,hassan2026se3} concern the problem of \emph{interpretation}, i.e., how a model can understand what a developer means, and SE~3.0 goes further by treating conversations and the tests derived from them as assets~\cite{hassan2026se3}. However, preserving intent requires more than interpretation. The burden of \emph{phrasing} can and should move to the AI; the burden of \emph{deciding} what the system must preserve remains with the owners of intent; and the burden of \emph{preserving} it must be shared among developers, agents, and tools. The limitations in Table~\ref{tab:limits} prevent current approaches from sharing this burden: (L1) intent is not represented as typed elements, cannot be told apart from a preference; (L2) humans are not involved during autonomous runs based on what the affected intent declares; (L3) only the code of agents, not their actions, is checked against intent; and (L4) trade-offs are fixed inside tools rather than declared by developers, as SE~3.0 deliberately does for its multi-objective search~\cite{hassan2026se3}. Existing work partially addresses these limitations without a holistic view; for each, we discuss how it relates to prior work, why it matters, and what it misses.

\begin{table}[t]
\caption{Four limitations of current AI-assisted software engineering in preserving developer intent.}
\label{tab:limits}
\small
\begin{tabularx}{\linewidth}{@{}p{3.1cm}XX@{}}
\toprule
\textbf{Limitation} & \textbf{Related work} & \textbf{What is missing} \\
\midrule
L1. Intent is a transient input &
Prompting techniques~\cite{wei2022cot,li2025scot,khojah2025prompt,shin2025prompt}; automatic prompt optimization~\cite{zhou2023ape,khattab2024dspy}; promptware engineering~\cite{chen2026promptware,liang2025prompts}; context files~\cite{chatlatanagulchai2025agentreadmes,sun2026cursorrules,gloaguen2026agentsmd}; spec-driven development~\cite{agarwal2026sdd,piskala2026sdd}; archived conversations~\cite{hassan2026se3}; requirements quality~\cite{iso29148,femmer2017smells}. &
Typed intent elements, quality models validated against agent behavior, reproducibility protocols, and evidence that persisted intent is honored over time. \\
\addlinespace
L2. Human oversight is fixed and coarse-grained &
Clarification approaches~\cite{mu2024clarifygpt,fakhoury2024ticoder,cosler2023nl2spec}; studies of developer--AI interaction~\cite{mozannar2024reading,liang2024usability,kumar2025agents,sabouri2025trust}; intent alignment methodologies~\cite{hassan2026se3,tacheny2026caia,nguyen2026sdad}; consultation requests~\cite{hassan2025sase}; mixed-initiative and levels of automation~\cite{horvitz1999mixed,parasuraman2000automation}. &
Decisions on \emph{when}, \emph{about what}, and \emph{whom} to involve, grounded in the criticality and reversibility that intent declares. \\
\addlinespace
L3. Verification is post-hoc and disconnected from intent &
Self-debugging and agentic repair~\cite{chen2024selfdebug,yang2024sweagent,bairi2024codeplan}; NL-to-specification translation~\cite{endres2024postconditions,cosler2023nl2spec,ma2025specgen}; runtime enforcement for agents~\cite{wang2026agentspec,bhardwaj2026abc,li2026vigil,zhou2026tellonce}. &
Checks on artifacts \emph{and agent actions} derived from, traced to, and revised with a persisted intent. \\
\addlinespace
L4. Optimization ignores developer-defined priorities &
Quality of AI-generated code~\cite{pearce2025asleep,vaithilingam2022expectation}; energy efficiency of generated code~\cite{apsan2026energy,cursaru2024energy}; multi-objective synthesis~\cite{hassan2026se3}. &
Priorities declared by the owners of intent, driving optimization across development and operation. \\
\bottomrule
\end{tabularx}
\end{table}

\paragraph{Limitation 1: Intent is a transient input rather than an engineering artifact.}
Prompt engineering, by construction, optimizes a single interaction~\cite{khojah2025prompt,li2025scot,shin2025prompt}, and automatic prompt optimization inherits this framing~\cite{zhou2023ape,khattab2024dspy}. Promptware engineering targets prompts that ship in LLM-based products~\cite{chen2026promptware,liang2025prompts}, not the intent that developers express \emph{to} an agent. Two observations explain why better interpreting such input is not enough. First, underspecification is epistemic, not linguistic: an intent can be perfectly phrased and still be incomplete, because much of what a system must satisfy lives in implicit knowledge~\cite{zave1997darkcorners}; in the motivating example, the fact that the volume was shared across environments was never said. Second, intent must outlive the conversation, because other developers and agents modify software months later in sessions with no knowledge of earlier ones; archived conversations~\cite{hassan2026se3} preserve what was expressed, but not the binding parts. Context files and SDD specifications are the first serious attempts to persist intent. Still, they mix hard constraints, conventions, and descriptions in free text~\cite{chatlatanagulchai2025agentreadmes,sun2026cursorrules}, rarely cover non-functional concerns~\cite{chatlatanagulchai2025agentreadmes}, decay~\cite{agarwal2026sdd}, and have uncertain effects on agent outcomes~\cite{gloaguen2026agentsmd}. Requirements engineering offers quality models for requirements~\cite{iso29148,femmer2017smells}. Still, none has been validated against how agents act on intent, and no reproducibility protocols tell researchers whether an intent leads to stable results across runs and models~\cite{ouyang2025nondeterminism,chen2026nlperturbator}. In the motivating example, the most important rule of the project had the same status as a style preference.

\begin{limitbox}{Limitation 1}
Intent is persisted, if at all, as free text or archived conversation, without typed elements, quality models validated against agent behavior, or reproducibility protocols. Persisting intent is not the same as preserving it.
\end{limitbox}

\paragraph{Limitation 2: Human oversight is fixed and coarse-grained.}
Decades of research on mixed-initiative interaction and levels of automation provide models of when automation should act and when it should defer to people~\cite{horvitz1999mixed,parasuraman2000automation}, and studies of developers confirm that their involvement in agentic workflows improves outcomes~\cite{kumar2025agents}. Clarification approaches~\cite{mu2024clarifygpt,fakhoury2024ticoder,cosler2023nl2spec}, the alignment step of CAIA~\cite{tacheny2026caia}, and human sign-off in spec-driven processes~\cite{nguyen2026sdad} involve the developer at \emph{predetermined} points, typically before generation or at acceptance. 
Involving humans -- especially for accepting a proposed solution -- entails hidden quality costs. Decision fatigue \cite{shalu2026cognitive} and lack of knowledge of implementation details might prevent developers from making deliberate decisions if their involvement is not carefully designed. 
SE~3.0 explicitly asks how many clarifying questions an AI teammate should ask~\cite{hassan2026se3}, and SASE lets agents raise consultation requests during execution~\cite{hassan2025sase}, two important steps toward adaptivity. What remains open is the basis for the decision: the moments that matter most combine the uncertainty of the agent, whose models are poor at reporting~\cite{xiong2024uncertainty,spiess2025calibration}, with the criticality and reversibility of an action, which only intent can declare. In the motivating example, the clarification that would have prevented the incident was needed mid-run, and the agent did not recognize it.

\begin{limitbox}{Limitation 2}
To our knowledge, no approach grounds the decision of when, about what, and whom to involve in a persisted intent, combining the uncertainty of the agent with the criticality and reversibility that intent declares for the affected elements.
\end{limitbox}

\paragraph{Limitation 3: Verification is post-hoc and disconnected from intent.}
Knowledge does not imply compliance: the agent in the motivating example could restate the rule it violated, and agents generally follow the instructions in context files, without this necessarily improving outcomes~\cite{gloaguen2026agentsmd}. Most verification and validation that accompanies AI-assisted development checks artifacts \emph{after} they are generated, for instance through self-debugging~\cite{chen2024selfdebug} or test loops~\cite{yang2024sweagent}, and spec--code consistency is checked at the end of a change rather than over time~\cite{agarwal2026sdd}. Translations from natural-language intent into formal artifacts~\cite{endres2024postconditions,cosler2023nl2spec,ma2025specgen} show that the gap between intent and formal reasoning can be bridged. Still, they produce specifications for a single function at a single point in time. Runtime enforcement~\cite{wang2026agentspec,bhardwaj2026abc,li2026vigil} and harness hooks~\cite{cursor2026hooks} do check actions before they are executed, and TellOnce turns corrections into revisable rules~\cite{zhou2026tellonce}. Still, their rules are written for the enforcement mechanism rather than derived from, traced to, and revised with the intent of the project in mind. Violations are therefore discovered through their consequences, which is tolerable for a failing test but not for an irreversible action: in the motivating example, no line of code was wrong; the violation was a single API call.

\begin{limitbox}{Limitation 3}
To our knowledge, no approach connects persisted intent, the verification and validation of code, plans, and actions before and after they take effect, and the revision of intent based on the evidence these checks produce.
\end{limitbox}

\paragraph{Limitation 4: Optimization ignores developer-defined priorities.}
Intent is not only about what a system does, but also about which properties take precedence when they conflict, and these priorities differ across projects and change over time. The literature on AI-generated code has documented problems with security~\cite{pearce2025asleep}, comprehensibility~\cite{vaithilingam2022expectation}, and energy efficiency, which varies with prompts, models, and platforms and rarely matches that of expert developers~\cite{apsan2026energy,cursaru2024energy}. Yet the objectives that tools optimize, and their relative weights, are fixed by the tool or hidden from the developer~\cite{hassan2026se3}, rather than derived from declared priorities, and context files rarely state such priorities~\cite{chatlatanagulchai2025agentreadmes}. The motivating example shows that the most consequential priority is not a quality attribute at all: the agent implicitly ranked task completion above safety, the opposite of what its owners intended. Furthermore, optimization typically stops at generation time, whereas latency, cost, and energy are only observable at runtime.

\begin{limitbox}{Limitation 4}
Priorities among safety, task completion, and quality attributes are fixed by tools or left implicit, rather than declared by the owners of intent and revisited at runtime.
\end{limitbox}
\section{The Vision: Intent Engineering}
\label{sec:vision}

The four limitations discussed in the previous section share a common root: developer intent is consumed as a prompt or, at best, persisted as text that agents can read, but it is not engineered as an artifact whose preservation can be checked. Our vision is to elevate developer intent to a first-class software artifact, with the same standing as requirements, design, code, and tests. We call the discipline that enables this vision \emph{intent engineering}. We characterize it through its object, the intent artifact (Section~\ref{sec:artifact}), and through five principles that any intent-based approach should satisfy (Section~\ref{sec:principles}): the first four answer, in order, the four limitations, and the fifth concerns how the discipline can keep pace with agents. 

\begin{figure}[h]
  \centering
  \includegraphics[width=0.9\linewidth]{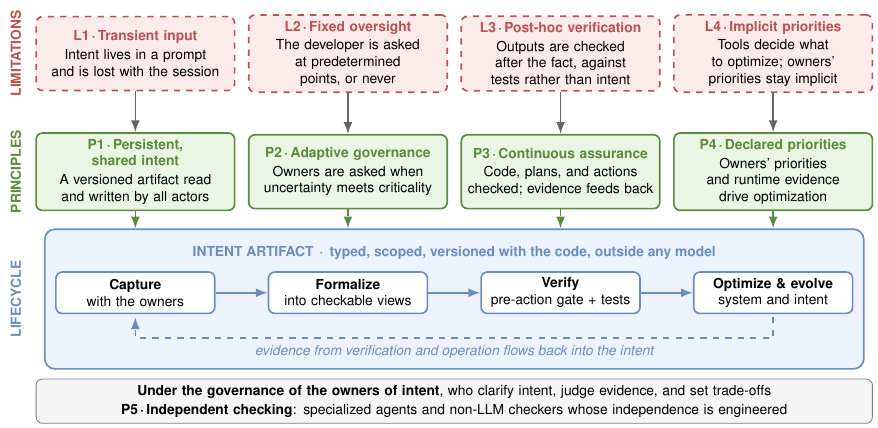}
  \caption{Intent engineering at a glance: the limitations of current practice, the principles that answer them, and the resulting lifecycle around the intent artifact, whose phases answer the four breakdowns of Figure~\ref{fig:pocketos}. 
  }
  \label{fig:ie}
  \Description{A three-row diagram. The top row shows four red dashed boxes with the limitations of current practice: L1 transient input, L2 fixed oversight, L3 post-hoc verification, L4 implicit priorities. Arrows lead to four green boxes in the middle row with the corresponding principles: P1 persistent shared intent, P2 adaptive governance, P3 continuous assurance, P4 declared priorities. These point to a blue band at the bottom, labeled intent artifact, containing the four phases: capture, formalize, verify and validate (with a pre-action gate), and optimize and evolve, with a dashed arrow carrying evidence back to capture. A gray bar at the bottom states that the lifecycle runs under the governance of intent owners and that P5, independent checking, distributes its activities among agents and checkers whose independence is engineered.}
\end{figure}

Figure~\ref{fig:ie} summarizes the vision. Its four lifecycle phases answer the four breakdowns in the motivating example (Figure~\ref{fig:pocketos}): capturing answers intent that is incomplete, formalizing intent that is not binding, verifying and validating unchecked intent, and optimizing and evolving intent that does not evolve. The limitations and principles, instead, are not meant to map one-to-one onto these breakdowns or phases. The limitations generalize the incident to the state of the art, and each principle applies to the whole lifecycle. However, P3 weighs mostly on verification and validation, P4 on optimization and evolution, whereas P5, shown below the lifecycle, concerns not what the phases do but who carries them out: the work of agents is checked by other agents or tools that do not share their information, model, or blind spots.

To establish the foundations of our vision, we first recall the notion of developer intent, building on prior work~\cite{endres2024postconditions,leveson2000intent,storey2026triple,tacheny2026caia}, and then define intent engineering, the discipline that we propose:

\begin{conceptdef}{Developer intent}
The explicit and implicit set of requirements, constraints, design decisions, operational objectives, governance rules, and trade-offs that specify the properties and behaviors a software system must preserve throughout its lifecycle.
\end{conceptdef}

\begin{conceptdef}{Intent engineering}
The discipline concerned with capturing developer intent, representing it as an explicit and versioned artifact, verifying and validating that the artifacts and actions through which humans and AI agents realize it comply with it, and optimizing and evolving the system and the intent together, under the governance of its owners.
\end{conceptdef}

When read in isolation, the first definition resembles requirements plus rationale, and intentionally so: intent engineering builds on requirements engineering rather than replacing it. What is new is the consumer and the granularity. Developer intent is consumed by fallible agents at every change, not by people at the start of a project, so it must be checkable at the level of individual agent \emph{actions}, not only after the system is delivered. Furthermore, much of it is implicit when work begins: surfacing implicit intent, as the motivating example shows, is a central task of the discipline, not a precondition. As in intent-based networking~\cite{rfc9315}, intent elements are the source from which tests, properties, policies, and monitors are derived, not those checks themselves.

\begin{table}[h]
\caption{Prompt engineering, context files and SDD, and intent engineering compared.}
\label{tab:pe-vs-ie}
\scriptsize
\begin{tabularx}{\linewidth}{@{}p{2.3cm}XXX@{}}
\toprule
 & \textbf{Prompt engineering} & \textbf{Context files and SDD} & \textbf{Intent engineering} \\
\midrule
Guiding question & How should I phrase this prompt so that the model behaves well? & What should agents know about this project? & What must remain true of the system, and how do we assess that it does? \\
Where intent lives & Inside the model's context, transiently & In the repository, as free text & Outside the model, as typed elements versioned with the code \\
Who consumes it & One model & Agents, and occasionally developers & Models, agents, tools, developers, auditors \\
Source of assurance & Quality of the model's output & Agent compliance; review at the end of a change & Verification and validation of code and actions against an explicit reference \\
Role of the developer & Author of requests, reviewer of outputs & Author and maintainer of the file & Owner and governor of intent throughout the lifecycle \\
\bottomrule
\end{tabularx}
\end{table}

\subsection{From Prompts to Intent Artifacts}
\label{sec:artifact}

The difference between prompt engineering and intent engineering is not one of degree but of perspective. Prompt engineering asks how to formulate a request so that a model behaves well in a given interaction; context files and SDD ask how to keep what was expressed available to agents; intent engineering asks what must remain true of the system over its lifetime, and how we can assess that it does. Table~\ref{tab:pe-vs-ie} contrasts the three perspectives. Models read an intent artifact, but so do tools, developers, and other agents, and it can be checked, versioned, and audited independently of any particular model. 

\begin{lstlisting}[style=intent,caption={Sketch of an intent artifact for the motivating example (syntax not normative).},label={lst:intent},float=h]
intent INT-042  "Protect production data from destructive agent actions"
  version: 3          owner: platform-team        status: binding
  scope:   env = production [resolved from deployment registry]; resources = { db/*, volumes/*, backups/* }
  constraint C1 (hard): forbids action.kind in { delete, drop, truncate, revoke }
                        unless approval.by in scope.owners and approval.explicit
  constraint C2 (hard): requires task.credentials.privileges <= task.needed_privileges
  assumption A1: resource identifiers may be shared across environments -> resolve before acting;
                 if unresolved, treat the resource as production
  rationale: "Backups share the volume lifecycle; deletion is not recoverable."
             derived-from: incident post-mortem 2026-04; decision ADR-017
  priority: safety > task.completion    # a task is completed only if safety holds
  verified_by: policy-check(agent.plan) [pre-action]; runtime-monitor(api.calls) [operation]
  trace:   PR-1187, ADR-017, tests/infra/test_no_destructive_ops.py
  evidence: 0 violations in last 412 agent runs; 3 escalations, all approved
\end{lstlisting}

What does an intent artifact look like? It must be richer than a prompt and lighter than a full formal specification, because it has to be written and read by developers in everyday work. Listing~\ref{lst:intent} sketches an example derived from the motivating example. We do not propose a concrete syntax here, which is part of the roadmap, but the sketch makes five properties concrete. Intent elements are \emph{typed}: constraints, assumptions, priorities, and rationale each have their own semantics, so that agents and tools can treat a hard constraint differently from a preference. They are \emph{scoped} to explicit parts of the system and of its environment, such as environments, resources, or tasks, resolved from authoritative metadata such as a deployment registry rather than from the beliefs of an agent. They carry \emph{rationale and provenance}~\cite{jansen2005decisions,dutoit2006rationale}, so that future developers and agents understand why a constraint exists and whether it still applies. They are \emph{linked to verification and validation}, pointing to the tests, formal properties, policies, and monitors that establish whether they are preserved~\cite{gotel1994traceability}. Finally, they accumulate \emph{evidence} from these checks and from operation, recorded as entries that name the intent element and its version, the checked artifact or action, the verdict, and the decision taken, which turns intent from a static document into a living artifact whose health can be measured. 
Each element also has an owner and a status in a simple lifecycle: it is \emph{proposed} (by a developer, by an agent from a conversation, or mined from issues, pull requests, context files, and specifications), \emph{validated} by its owner, \emph{bound} once its checks are in place, \emph{flagged} when evidence contradicts it, and then \emph{revised} or \emph{retired}.

\subsection{Principles of Intent Engineering}
\label{sec:principles}

Each principle is a short claim about what any intent-based approach should satisfy, followed by the limitation it addresses and the foundations it builds on (Section~\ref{sec:sota-foundations}). The first four state what intent engineering must achieve; the fifth explains how it can keep pace with agents.

\paragraph{Principle 1: Intent is a persistent artifact shared by all actors.}
Intent has a single, persistent home, the intent artifact, which every actor (developers, agents, and tools) reads and writes. This principle addresses the first limitation (L1): intent exists only as a transient input. Requirements engineering has long shown that implicit assumptions must be made explicit and rationale recorded along with goals~\cite{zave1997darkcorners,vanlamsweerde2001goal,leveson2000intent}; these are exactly the concerns that agents now consume, and lose, in natural language. Making intent persistent and shared lets it survive across sessions, agents, and developers, and gives all other activities a common reference.

\paragraph{Principle 2: Intent owners govern it.}
Intent owners decide what the system must preserve, remain accountable for it, and are involved when their judgment is needed. This principle addresses the second limitation (L2): human oversight is fixed and coarse-grained. Owners are neither passive consumers of agent output nor approvers of every step, but \emph{governors} of intent. Ownership is assigned per intent element and drawn from all stakeholders: developers own most functional and design intent, but security, compliance, operations, and product teams own the elements that concern them, as the owner field in Listing~\ref{lst:intent} indicates. Involvement must be \emph{adaptive}, driven by the uncertainty of the agent, the criticality and reversibility that intent declares, and the potential impact of a wrong assumption, in the tradition of mixed-initiative interaction~\cite{horvitz1999mixed,parasuraman2000automation}. It must also be \emph{structured}, through three kinds of interaction: clarifying what is meant, judging whether evidence shows that it was preserved, and deciding which trade-offs are acceptable.

\paragraph{Principle 3: Assurance starts from intent, never stops, and feeds back into it.}
Intent is checked before it is used, the artifacts and actions that realize it are checked against it throughout their life, and what these checks reveal flows back into the intent. This principle addresses the third limitation (L3): verification and validation happen after software artifacts are generated and are disconnected from intent. The motivating example showed that violations may lie in agent actions rather than in code. Assurance covers verification and validation in the broad sense: formal checks, functional and non-functional testing, and trade-off analysis. It moves upstream, to the intent itself, checking its quality before code is generated, and keeps running downstream, checking code, plans, and actions against the intent during generation, evolution, and operation; for actions, this means a \emph{pre-action gate} that evaluates a planned call against the applicable constraints before it is executed. Assurance builds on the translation of intent into formal artifacts and on testing without precise oracles~\cite{endres2024postconditions,barr2014oracle,zhang2022mltesting}. It is also a learning process: every clarification, violation, trade-off decision, and runtime observation is recorded as evidence, so that the intent evolves with the knowledge acquired during development and operation, and its checks evolve with it. Recurring problems are then fixed at their source rather than patched in the code.

\paragraph{Principle 4: Intent declares priorities and extends into operation.}
Intent owners declare which properties take precedence when they conflict, and these priorities guide the system from generation into operation. This principle addresses the fourth limitation (L4): priorities are fixed by tools or left implicit. Priorities range from safety over task completion to trade-offs among maintainability, performance, operational cost, and energy efficiency, many of which are only observable in deployment and operation. Research on requirements for self-adaptive systems shows how requirements can be monitored and relaxed at runtime~\cite{sawyer2010reqaware,whittle2009relax}; intent engineering applies the same idea to the intent behind AI-generated systems, so that optimization answers to the owners of intent rather than to tool defaults, and runtime evidence can challenge assumptions made during development.

\paragraph{Principle 5: Independent checking, engineered rather than assumed.}
The activities of intent engineering are distributed among agents and checkers whose independence is engineered rather than assumed. Agents produce work at a pace no developer can match~\cite{li2026aidev}, so intent engineering must largely be carried out by agents, yet a single agent that interprets intent, writes code, and judges its own work would confirm its own misunderstandings. It should therefore distribute its activities among agents and tools specialized by concern, separating synthesis from the authority to approve its results~\cite{hong2024metagpt,nguyen2026sdad}. Specialization alone does not give independence: versions developed independently fail in correlated ways~\cite{knight1986independence}, and language models favor their own generations~\cite{panickssery2024selfpref}. Independence must therefore be engineered by using different models and different information for producers and checkers, and by relying on non-language-model checkers, such as policy engines, type checkers, and model checkers, wherever intent allows.


\begin{visionbox}
In intent engineering, developer intent is a persistent, versioned, and verifiable artifact that lives outside any model. AI agents capture and formalize it with its owners, verify and validate code and actions against it, and optimize the system according to it, while intent owners govern the process at the moments that matter. Trust in AI-assisted development then rests on engineering intent, not on interpreting prompts.
\end{visionbox}
\section{Research Roadmap: Challenges and Open Questions}
\label{sec:roadmap}
To see what realizing the vision requires, consider again the PocketOS scenario, this time under intent engineering. When the project was set up, the rule against destructive actions would have been captured as a typed, hard constraint scoped to production resources (constraint C1 in Listing~\ref{lst:intent}). While formalizing it, agents would have noticed that the constraint depends on knowing which resources and credentials can reach production, and would have asked the developer to make this explicit, producing a least-privilege constraint (C2) and an explicit assumption about identifiers shared across environments (A1). Months later, when the agent working on the staging task planned to delete a volume, the planned API call would have passed through a pre-action gate. Crucially, the gate would not have relied on the agent's belief that the volume belonged only to staging, which is exactly what the agent got wrong, but on the deployment registry named in the scope of the intent: either the registry showed that the volume was also used by production, so that the call fell under C1, or the scope could not be resolved, so that A1 required treating the resource as production. In both cases, the irreversible action would have been escalated to the platform team, the owner of the intent, as a blocking question instead of being left to a guess. The answer, together with the evidence that triggered it, would have become a new version of the intent, so that every future agent and developer would inherit the lesson. The scenario can also fail, and the failures are instructive: if the registry itself is wrong, or if the agent reaches the provider through a path that bypasses the gate, such as the legacy endpoint in the incident, the gate sees nothing to stop. Intent engineering cannot remove these failure modes, but it makes them explicit as assumptions of the intent, which can be checked and monitored rather than discovered through their consequences.

\begin{figure}[t]
  \centering
  \includegraphics[width=0.9\linewidth]{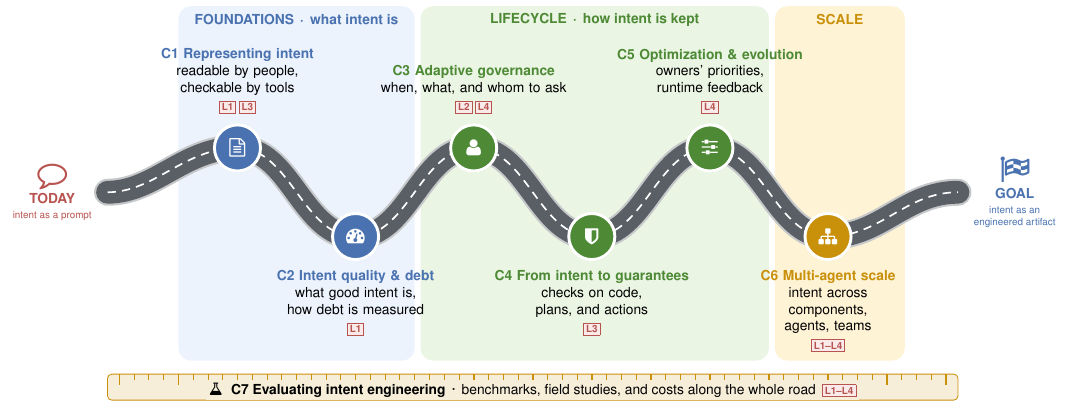}
  \caption{The research roadmap: seven challenges from intent as a prompt to intent as an engineered artifact. Red tags mark the limitations each challenge addresses.}
  \label{fig:roadmap}
  \Description{A road drawn from left to right, from a speech bubble labeled Today, intent as a prompt, to a checkered flag labeled Goal, intent as an engineered artifact. Six milestones lie on the road within three colored stages: Foundations with C1 Representing intent (L1, L3) and C2 Intent quality and debt (L1); Lifecycle with C3 Adaptive governance (L2, L4), C4 From intent to guarantees (L3), and C5 Optimization and evolution (L4); Scale with C6 Multi-agent scale (L1 to L4). A measuring tape along the whole road represents C7 Evaluating intent engineering (L1 to L4).}
\end{figure}

None of these steps requires a better prompt, but each relies on capabilities that do not exist yet: typed constraints, a way to tell that a rule is incomplete, a model of when to stop and ask, checks on plans and not only on code, and priorities that agents can act on; all become harder when several agents share the intent, and their benefits must be demonstrated. These needs define the seven challenges of our roadmap. Figure~\ref{fig:roadmap} organizes them in three stages: the \emph{foundations} define what intent is and how its quality can be assessed (C1--C2); the \emph{lifecycle} challenges concern how intent is kept by governing it, verifying and validating against it, and optimizing according to it (C3--C5); and \emph{scale} concerns intent that spreads across components, agents, and teams (C6). Evaluation (C7) cuts across all of them. Each challenge is framed by one open question. The challenges also follow the principles and the lifecycle phases of Figure~\ref{fig:ie}: since each principle answers the limitation with the same number, the limitations attached to each challenge in Figure~\ref{fig:roadmap} indicate the principles it serves, while the foundations (C1--C2) underpin capture and formalization and the lifecycle challenges (C3--C5) concern governance, verification and validation, and optimization and evolution.

\subsection{C1: Representing Intent}
\label{sec:c1}

Intent is heterogeneous: functional behavior, architectural boundaries, governance rules, priorities, assumptions, non-functional constraints, and rationale have different natural formalisms, from contracts and temporal logic to architectural rules and multi-objective preferences. A representation that is too informal cannot be checked (L1, L3); one that is too formal will not be written or read by developers. The challenge is to design representations that are \emph{layered}, linking a natural-language view for humans to semi-formal and formal views for tools, and \emph{modular}, so that intent can be composed, scoped, and inherited across projects, components, and tasks, while coexisting with requirements documents, decision records, context files, SDD specifications, and agent skills rather than adding yet another document to keep in sync. For code assistants, that means reading a structured description of what is mandatory, what is preferred, under which assumptions, and why, instead of an undifferentiated block of instructions.

\oq{How can intent be represented so that developers can write and read it and tools can check it?}

\subsection{C2: Intent Quality and Intent Debt}
\label{sec:c2}

To engineer intent, we must distinguish good intent from bad, and know how much intent debt a project carries (L1). Intent quality needs operational definitions of dimensions such as completeness, consistency, robustness to rephrasing, and alignment with the codebase, building on requirements quality research~\cite{femmer2017smells} but validated against how agents actually act; intent debt~\cite{storey2026triple} needs observable indicators, such as the decay of specifications, the divergence between context files and code, recurring clarification requests, or reverted agent changes. Together with the evidence that each intent element accumulates, these indicators would make the health of intent measurable over time, so that its degradation can be detected before it causes a failure. Since the same intent can lead to different systems across runs and models~\cite{ouyang2025nondeterminism,chen2026nlperturbator}, quality also concerns the stability that intent induces. Datasets of agent activity, context files, specifications, and skills~\cite{li2026aidev,chatlatanagulchai2025agentreadmes,agarwal2027specmine,destefanis2027gitskills} make it possible to study this at scale and are the first building blocks of the benchmarks the discipline needs. For code assistants, measurable intent quality would mean assessing a request \emph{before} acting on it, pointing out what is missing rather than silently filling the gaps.

\oq{What makes intent good, and how can its quality and the intent debt of a project be measured?}

\subsection{C3: Adaptive Governance}
\label{sec:c3}
The attention of the intent owners is the scarcest resource in AI-assisted development: asking for confirmation on every action makes approval meaningless, while never asking leads to incidents like our motivating example (L2). The challenge is to build decision models that determine when an agent should involve a human, about what, whom, and through which modality. Such models need estimates of the agent's uncertainty, which language models are poor at reporting~\cite{xiong2024uncertainty,spiess2025calibration}, combined with the criticality and reversibility that intent declares. They need an understanding of the human side: which interactions (clarifying questions, examples, tests, summaries of formal constraints, deferred review items) help people validate intent, at what cognitive cost, and how trust evolves over long periods~\cite{sabouri2025trust,kumar2025agents}. Governance also covers priorities (L4), which owners must be able to revise without micromanaging. Code assistants would then become collaborators that know when their own judgment is not enough.

\oq{When, about what, and how should agents involve the owners of intent in its governance?}

\subsection{C4: From Intent to Continuous Guarantees}
\label{sec:c4}

Formalizing intent and verifying and validating against it are two halves of the same problem (L3). LLMs can translate natural language into formal artifacts~\cite{endres2024postconditions,cosler2023nl2spec,ma2025specgen}. Still, a wrong formalization may be worse than none, so owners must be able to validate formalizations without reading formal notation, and disagreements between views must be detectable. Checks must be derived from intent and kept consistent with it as intent and code evolve, cover non-functional intent observable only at runtime, and extend to the plans and tool calls of agents without blocking legitimate work. Runtime enforcement~\cite{wang2026agentspec,bhardwaj2026abc,li2026vigil} provides the mechanisms, but the open problem is deriving their rules from intent, keeping them traced to it, and feeding their verdicts back into it. Checks must also be independent: since independently built versions can fail together~\cite{knight1986independence} and models favor their own outputs~\cite{panickssery2024selfpref}, how much independence is needed, and how to achieve and measure it, is part of this challenge. For code assistants, this means their actions are no longer taken on trust.

\oq{How can intent be turned into guarantees that hold continuously for code, plans, and actions as intent and system co-evolve?}

\subsection{C5: Intent-Aware Optimization and Evolution}
\label{sec:c5}
AI-generated systems must remain understandable and efficient with respect to the priorities their owners declared (L4). The difficulty is threefold. Priorities and trade-offs among safety, maintainability, performance, cost, and energy must be expressible in a form agents can act on, with conflicts surfaced rather than silently decided; optimizations of code and deployments must provably preserve functional intent, which ties this challenge to C4; and properties observable only at runtime must flow back into the intent, prompting the revision of priorities that the observed behavior contradicts~\cite{sawyer2010reqaware}. As requirements change, the history of intent must also be preserved and its impact traced, so that the system remains auditable. Code assistants would then optimize for what their owners value, and help maintain the intent rather than consume it once.

\oq{How can software systems be optimized and evolved according to the priorities of developers without betraying their intent?}

\subsection{C6: Intent Across Distributed and Multi-Agent Systems}
\label{sec:c6}
In distributed systems, intent is also distributed, and global properties emerge from the interaction of components. When several agents and developers work concurrently~\cite{hong2024metagpt}, each holds a fragment of the intent, and locally valid decisions may violate global intent, as when a retry policy change in one service breaks the latency budget of another. The challenge touches all four limitations: intent must be compositional (L1), involvement must be coordinated across teams and agents (L2), verification and validation must reason about interactions (L3), and optimization must account for system-wide trade-offs (L4). Solving it would let teams of code assistants share, negotiate, and respect a common intent rather than optimize their own fragment.

\oq{How can intent be split, shared, and kept consistent across components, agents, and teams?}

\subsection{C7: Evaluating Intent Engineering}
\label{sec:c7}

Pass rates on benchmarks of isolated tasks measure whether a single generation is correct, not whether intent is preserved over the life of a system. Evaluating intent engineering requires longitudinal studies that follow intent through capture, implementation, evolution, and operation; benchmarks that include intent artifacts, their versions, and their checks; and field studies of defects, incidents, and maintenance effort. It also requires an honest accounting of costs so teams can decide how much intent engineering a project needs, and attention to education so future engineers learn to specify, govern, and audit AI-assisted development rather than only prompt it.

\oq{Does intent engineering preserve intent better than current practice, and at what cost?}
\section{Conclusion}
\label{sec:conclusion}
Research on prompt engineering has improved how developers interact with models, and recent work rightly aims to relieve developers of the craft of phrasing. In this article, we focused on a complementary question: what happens to intent after it has been expressed. As AI agents take over more of the implementation, developer intent becomes the specification of the systems they build, and losing it has consequences that no improvement in phrasing can prevent, as our motivating example shows. Intent engineering addresses the problem at its root by making intent a persistent, verifiable, and governed artifact that lives outside any model. Its principles organize intent handling into a continuous lifecycle of capture, formalization, verification and validation, and optimization and evolution, under the governance of intent owners, who have the final say. The bottom-up adoption of context files and spec-driven development shows that practitioners are already looking for something similar. We hope that the challenges and open questions outlined here will help the software engineering community turn it into a discipline.

\begin{acks}
This work has been partially supported by the PRIN 2026 project \textit{``PRESERVE: Preserving Developer Intent in Trustworthy AI-Assisted Software Engineering''}, funded by the Italian Ministry of University and Research (MUR).
\end{acks}

\bibliographystyle{ACM-Reference-Format}
\bibliography{references}

\end{document}